\documentclass[11pt,a4paper]{article}
\usepackage{jcappub}
\usepackage{booktabs}
\numberwithin{equation}{section}

\newcommand{\Mpl}{M_{\rm Pl}}
\newcommand{\dd}{\mathrm d}
\newcommand{\cs}{c_s}
\newcommand{\rhog}{\rho_{\rm grad}}
\newcommand{\rhok}{\rho_{\rm kin}}
\newcommand{\Rgrad}{\mathcal R_{\rm grad}}
\newcommand{\Rmax}{\mathcal R_{\rm max}}
\newcommand{\avg}[1]{\left\langle #1\right\rangle}

\title{Enhanced chiral gravitational waves\protect\\
from non-canonical axion inflation\protect\\
with homogeneous backreaction}

\author[a,b]{Jun'ya Kume}
\affiliation[a]{Department of Physics and Helsinki Institute of Physics, PL 64, FI-00014 University of Helsinki, Finland}
\affiliation[b]{Research Center for the Early Universe (RESCEU), Graduate School of Science, The University of Tokyo, Hongo 7-3-1, Bunkyo-ku, Tokyo 113-0033, Japan}
\emailAdd{junya.kume@helsinki.fi}

\abstract{%
The gauge fields that source a chiral gravitational wave (GW) background in axion inflation also generate inflaton fluctuations.
If these fluctuations appreciably modify gauge production, GW predictions based on a homogeneous inflaton become unreliable.
We ask whether a non-canonical kinetic term can enhance the GW signal while keeping inflaton gradients small, even in the presence of significant gauge backreaction.
To test the homogeneous approximation, we monitor the fractional change in the inflaton kinetic density due to spatial gradients.
We first compare canonical and non-canonical models with nearly identical histories of the gauge production parameter $\xi$ in the absence of backreaction.
Including backreaction yields a GW peak about seventeen times higher in the non-canonical model, with small gradients in both cases.
We then scan the gauge coupling and the potential slope for a canonical inflaton and three non-canonical benchmarks with power-law kinetic terms.
All three non-canonical benchmarks admit nearly maximally chiral signals with present-day peak amplitudes $\Omega_{\rm GW,0}h^2\sim10^{-8}$ while the gradient correction stays below $5\%$ throughout the evolution.
At fixed gauge coupling, the largest GW peak consistent with this bound can be more than an order of magnitude higher in the non-canonical case.
These results further motivate searches for circular polarization as a probe of parity violation during inflation.}

\begin{document}
\maketitle

\section{Introduction}\label{sec:intro}
An axion inflaton coupled to an Abelian gauge field through the Chern--Simons interaction $\phi F\widetilde F$ can generate a chiral background of gravitational waves (GWs).
As the axion rolls, it amplifies one helicity of the gauge field~\cite{Garretson:1992vt,Anber:2006xt,Anber:2009ua}, whose anisotropic stress sources tensor perturbations~\cite{Sorbo:2011rz,Anber:2012du}.
The same gauge quanta source non-Gaussian inflaton fluctuations through inverse decay~\cite{Barnaby:2010vf,Barnaby:2011vw}.
On cosmic microwave background (CMB) scales, measurements of the scalar bispectrum therefore constrain the axion--gauge coupling for a canonical inflaton~\cite{Planck:2015zfm,Jamieson:2025ngu}.
If gauge production becomes efficient later in inflation, the GW signal can instead peak on much smaller scales, including those probed by interferometers~\cite{Cook:2011hg,Barnaby:2011qe,Domcke:2016bkh}.

Predicting the GW spectrum in this regime requires following the motion of the inflaton as it loses energy to the gauge fields~\cite{Anber:2009ua}.
Gauge amplification is exponentially sensitive to the velocity of the inflaton in Hubble units, precisely the quantity affected by this energy loss.
A widely used approximation is to include the force exerted by the gauge fields on the homogeneous inflaton, but to neglect the effect of inflaton fluctuations on the gauge fields.
In this approximation, known as \emph{homogeneous backreaction}, the gauge modes evolve independently for a given inflaton trajectory.
This makes it possible to follow the individual modes together with the homogeneous inflaton~\cite{Cheng:2015oqa,Notari:2016npn,DallAgata:2019yrr} or, alternatively, to evolve a hierarchy of gauge-field correlators in the gradient expansion formalism~\cite{Sobol:2019xls,Gorbar:2021rlt}.
In either description, the gauge force at a given time depends on modes amplified during the preceding motion of the inflaton.
This delayed response can lead to oscillations of the inflaton velocity~\cite{Domcke:2020zez,Peloso:2022ovc,vonEckardstein:2023gwk}.%
\footnote{For recent studies identifying conditions under which the homogeneous solution is stable against time-dependent perturbations, see Refs.~\cite{Sobol:2026nfh,Kulkarni:2026hih}.}
Garc\'ia-Bellido et al.~\cite{Garcia-Bellido:2023ser} showed how the ensuing bursts of gauge production can leave a sequence of peaks in the GW spectrum (see also Refs.~\cite{Ozsoy:2024apn,vonEckardstein:2025oic}).

The inflaton fluctuations generated by inverse decay can, however, change this picture.
Spatial variations of the inflaton couple gauge modes of different momenta and thereby modify the source of the GWs.
Lattice simulations, initially used to study gauge preheating~\cite{Adshead:2015pva,Adshead:2018doq}, have been extended to follow the coupled fields during inflation~\cite{Caravano:2021bfn,Caravano:2022epk,Sharma:2024nfu}.
In particular, simulations of the last few e-folds of inflation have found examples in which the oscillations predicted by homogeneous backreaction are strongly damped once inflaton gradients grow~\cite{Figueroa:2023oxc,Figueroa:2024rkr,Lizarraga:2025aiw}.
Extending such simulations over many e-folds is challenging: as the band of amplified modes moves to larger comoving momenta, the range of scales to be resolved grows exponentially.
This limits the range of potentials and couplings for which the full production history can be followed on a lattice~\cite{Barbon:2025wjl,Domcke:2026fjo}.

An important question is therefore whether the gauge fields can appreciably slow the inflaton without inducing large spatial variations in its motion.
For a canonical inflaton, a useful diagnostic is the ratio of the gradient energy of the fluctuations to the kinetic energy of the homogeneous field~\cite{Domcke:2023tnn,Barbon:2025wjl}.
The reason for comparing with the kinetic energy rather than the total energy is that gauge production is driven by the velocity of the inflaton, even when the potential dominates its energy density.
Comparisons with lattice simulations~\cite{Domcke:2023tnn} and direct estimates of the correction to the gauge force~\cite{Domcke:2026fjo} indicate that, in the canonical examples studied, inhomogeneities can affect the evolution even when this ratio is only a few percent.
Although the precise threshold depends on the dynamics, these studies provide a useful indication of the level at which the homogeneous approximation should be scrutinized.
Following the gauge modes through successive episodes of production, Barbon et al.~\cite{Barbon:2025wjl} computed the inflaton fluctuations perturbatively on the resulting background.
They found examples in which the gradient energy remains small compared with the inflaton kinetic energy throughout inflation despite significant gauge backreaction.

Can one obtain a substantially stronger GW signal without increasing these gradients by a comparable amount?
A possible way to do so is suggested by our earlier work on axion inflation with a non-canonical kinetic term~\cite{Kume:2025lvz}.
In the regime of weak backreaction and nearly stationary gauge production, we found that a smaller scalar sound speed can suppress the sourced scalar fluctuations relative to the tensors.
On CMB scales this allows for a larger chiral GW signal consistent with the bounds on scalar non-Gaussianity.
On the smaller scales of interest here, the scalar fluctuations play a different role in our analysis: they test the approximation used to predict the GW source itself.
Once backreaction becomes important, changing the kinetic term also changes the motion of the inflaton and hence the gauge fields sourcing both types of perturbations.

To study how the kinetic term affects the response to backreaction, we first compare a canonical model and a model with a power-law kinetic term.
We choose their potentials so that the gauge production parameter $\xi=\dot\varphi/(2Hf)$ follows nearly the same trajectory in the absence of backreaction.
Restoring the gauge force leads to markedly different trajectories and to a much higher GW peak in the non-canonical example.

We then scan the gauge coupling and the slope of the potential, comparing the largest GW signals attainable at each coupling under a common bound on the inflaton gradients.
For a non-canonical field, the gradient energy of the fluctuations need not coincide with the gradient contribution omitted from the Friedmann equation.
We use the magnitude of the fractional change in the inflaton rest-frame kinetic density due to gradients, which reduces to the usual energy ratio in the canonical limit.
For the power laws considered here this is a conservative choice: it also bounds the relative gradient corrections to the scalar terms in the background equations identified in App.~\ref{app:gradient}.
Requiring this diagnostic to remain below $5\%$ throughout the evolution, we find nearly maximally chiral signals with $\Omega_{\rm GW,0}h^2\sim10^{-8}$ at the peak for each of the three non-canonical benchmarks.
At fixed gauge coupling, the largest GW amplitude compatible with this criterion can exceed its canonical counterpart by more than an order of magnitude.

Section~\ref{sec:model} gives the coupled evolution equations and defines the scalar-gradient diagnostic and the present-day GW spectrum.
Sections~\ref{sec:comparison} and~\ref{sec:scan} present the matched trajectories and the fixed-coupling comparison, respectively, and Sec.~\ref{sec:discussion} discusses the results.
The benchmark potentials, gradient diagnostic, numerical method, and additional scan maps are detailed in Apps.~\ref{app:potential}--\ref{app:scan-maps}.

\section{Model and analytic understanding}\label{sec:model}

\subsection{The coupled axion--gauge system}
We consider a pseudo-scalar inflaton $\phi$ with a shift-symmetric kinetic function $K(X)$ and action
\begin{equation}
 \begin{aligned}
 S&=\int\dd^4x\sqrt{-g}\left[
 \frac{\Mpl^2}{2}R+K(X)-V(\phi)
 -\frac14F_{\mu\nu}F^{\mu\nu}
 -\frac{\phi}{4f}F_{\mu\nu}\widetilde F^{\mu\nu}\right],\\
 X&=-\frac12g^{\mu\nu}\partial_\mu\phi\partial_\nu\phi .
 \end{aligned}
 \label{eq:action}
\end{equation}
Here $\Mpl$ is the reduced Planck mass, 
$F_{\mu\nu}=\partial_\mu A_\nu - \partial_\nu A_\mu$ is the gauge field strength,
$\widetilde F^{\mu\nu}=\epsilon^{\mu\nu\rho\sigma}F_{\rho\sigma}/(2\sqrt{-g})$, and $\epsilon^{0123}=1$.
The axial coupling respects a constant shift of $\phi$ up to a total derivative, as reviewed in Ref.~\cite{Pajer:2013fsa}.
We write the (classical) scalar field as $\phi=\varphi(t)+\delta\phi(t,\vec{x})$ and take the mostly positive signature for the Friedmann--Lema\^itre--Robertson--Walker line element,
\begin{equation}
d s^2 = - d t^2 + a^2 d \vec{x}^2 = a^2 \left[ - d \tau^2 + d \vec{x}^2 \right]. 
\end{equation}
After quantization, hats denote gauge-field and perturbation operators, while $\varphi$ and the background coefficients remain classical quantities.
Dots denote cosmic-time derivatives, and primes on mode functions and background quantities denote conformal-time derivatives. Derivatives with respect to $N=\ln a$ are written explicitly.
We follow the notation of Refs.~\cite{Kume:2025lvz,Barbon:2025wjl}, writing $K_{,n}\equiv\partial^nK/\partial X^n$, and then define the quantities
\begin{equation}
 D\equiv K_{,1}+2XK_{,2},\qquad
 \cs^2\equiv\frac{K_{,1}}{D},\qquad
 \rhok\equiv2XK_{,1}-K .
 \label{eq:coefficients}
\end{equation}
Here $D$ multiplies the inflaton acceleration in the background equation, $\cs$ is the propagation speed of scalar perturbations~\cite{Armendariz-Picon:1999hyi,Garriga:1999vw}, and $\rhok$ is the kinetic energy density of the homogeneous inflaton.
These quantities are evaluated on the background, with $X=\dot\varphi^2/2$.
The conditions $D>0$ and $K_{,1}>0$ ensure a positive coefficient for the scalar time-derivative term and a positive squared sound speed.
The canonical limit is $K=X$, for which $D=K_{,1}=\cs^2=1$ and $\rhok=X$.

The numerical examples below follow the design of scalar potential $V(\phi)$ in Refs.~\cite{Garcia-Bellido:2023ser,Barbon:2025wjl}, with a gently sloping initial branch, a steeper intermediate region and a shallow final branch.
This design allows an initially slowly rolling axion to accelerate into a finite period of efficient gauge production, followed by a stage in which production becomes negligible.
The piecewise potential used for the canonical reference and the scans, together with the reconstruction used for the matched non-canonical example, is specified in App.~\ref{app:potential}.

In the gauge $A_0=\partial_iA_i=0$, we use the Fourier and polarization conventions of Ref.~\cite{Barbon:2025wjl}:
\begin{align}
 \hat A_i(\tau,\vec{x})
 &=\int\frac{\dd^3k}{(2\pi)^{3/2}}\,
 e^{i\vec{k}\cdot\vec{x}}
 \sum_{\lambda=\pm}\epsilon_{i,\lambda}(\hat{k})
 \hat A_\lambda(\tau,\vec{k}),\label{eq:gauge-expansion}\\
 \hat A_\lambda(\tau,\vec{k})
 &=A_\lambda(\tau,k)\hat a_\lambda(\vec{k})
 +A_\lambda^*(\tau,k)\hat a_\lambda^\dagger(-\vec{k}),
 \label{eq:gauge-quantization}
\end{align}
with $\hat{k}\equiv\vec{k}/k$.
The polarization vectors obey $\vec{k}\cdot\vec{\epsilon}_\lambda=0$, $i\vec{k}\times\vec{\epsilon}_\lambda=\lambda k\vec{\epsilon}_\lambda$, $\vec{\epsilon}_\lambda^*\cdot\vec{\epsilon}_{\lambda'}=\delta_{\lambda\lambda'}$, and $\vec{\epsilon}_\lambda(-\hat{k})=\vec{\epsilon}_\lambda^*(\hat{k})$.
The creation and annihilation operators satisfy
\begin{equation}
 [\hat a_\lambda(\vec{k}),\hat a_{\lambda'}^\dagger(\vec{k}')]
 =\delta_{\lambda\lambda'}\delta^{(3)}(\vec{k}-\vec{k}').
 \label{eq:gauge-commutator}
\end{equation}
Throughout, $\avg{\hat{\mathcal O}}\equiv\langle0_{\rm in}|\hat{\mathcal O}|0_{\rm in}\rangle$ denotes an expectation value in the initial adiabatic vacuum, with $\hat a_\lambda(\vec{k})|0_{\rm in}\rangle=0$.
Operators are in the Heisenberg picture.

On the homogeneous inflaton background, the mode functions $A_\lambda(\tau,k)$ satisfy
\begin{equation}
 A_\lambda''+\left(k^2-2\lambda k\xi aH\right)A_\lambda=0,
 \qquad \xi\equiv\frac{\dot\varphi}{2Hf}.
 \label{eq:gauge}
\end{equation}
For $\dot\varphi>0$, the positive helicity becomes tachyonic when $k/(aH)<2\xi$.
The initial adiabatic vacuum is specified by the positive-frequency condition $A_\lambda\simeq e^{-ik\tau}/\sqrt{2k}$ at $k/(aH)\gg\max(1,2|\xi|)$.
For slowly varying $\xi$, the amplified solution has an exponential dependence on $\xi$.

The amplified gauge field in turn backreacts on the homogeneous background through the physical electric and magnetic operators,
\begin{equation}
\hat{E}_i \equiv - \frac{1}{a^2} \hat{A}_i', \qquad
\hat{B}_i \equiv \frac{1}{a^2} \epsilon_{ijk} \partial_j \hat{A}_k. 
\label{eq:electromagnetic-fields}
\end{equation}
Their statistically homogeneous expectation values provide the spatially averaged sources in the background equations,
\begin{align}
 3\Mpl^2H^2&=\rhok+V+\rho_A, \qquad \rho_A=\frac12\avg{\hat{E}_i\hat{E}_i+\hat{B}_i\hat{B}_i},\label{eq:friedmann}\\
 -\Mpl^2\dot H&=XK_{,1}+\frac23\rho_A,\label{eq:hdot}\\
 D\ddot\varphi+3HK_{,1}\dot\varphi+V_{,\varphi}&=\frac1f\avg{\hat{E}_i\hat{B}_i}.
 \label{eq:phi-background}
\end{align}
The gauge expectation values are evaluated over the amplified modes, excluding the ultraviolet vacuum modes.
These equations include the energy transfer between the homogeneous axion and the gauge field.

We solve this coupled system following the numerical method of Refs.~\cite{Garcia-Bellido:2023ser,Barbon:2025wjl}, generalized to the kinetic function $K(X)$.
The gauge modes on a logarithmic momentum grid are evolved together with the homogeneous inflaton and the Hubble rate, with their expectation values providing the backreaction on the background.
This coupled evolution retains the production history of each mode, rather than replacing the gauge force by a function of the instantaneous $\xi$.
The rescaled evolution equations and the treatment of ultraviolet modes are described in App.~\ref{app:numerics}.
Scalar inhomogeneities are then computed perturbatively on the resulting background.

\subsection{Power-law kinetics and scalar inertia}

Our examples below use the power-law kinetic function~\cite{Unnikrishnan:2012zu}
\begin{equation}
 K(X)=M\left(\frac{X}{M}\right)^\alpha,
 \qquad \widetilde M\equiv\frac{M}{V_0},
 \label{eq:powerlaw}
\end{equation}
Here $M$ has mass dimension four and $V_0$ is the initial potential energy.
The dimensionless parameter $\widetilde M=M/V_0$ labels our benchmarks.
For this model, we find
\begin{equation}
 K_{,1}=\alpha\left(\frac{X}{M}\right)^{\alpha-1},\qquad
 D=(2\alpha-1)K_{,1},\qquad
 \cs^2=\frac1{2\alpha-1},\qquad
 \rhok=(2\alpha-1)K.
 \label{eq:powerlaw-properties}
\end{equation}
The sound speed is constant, but the inertia $D$ evolves with the kinetic energy.
Large $D$ is therefore a property of the trajectory, not simply of the exponent $\alpha$.
This kinetic function is distinct from a field-dependent normalization $K=Z(\phi)X$, as in the Einstein-frame model of Ref.~\cite{Domcke:2017fix}, which changes the background motion but leaves $\cs=1$.

The effect of the kinetic function on the background response is particularly transparent in terms of the homogeneous momentum $\pi=K_{,1}\dot\varphi$.
Equation~\eqref{eq:phi-background} becomes
\begin{equation}
 \dot\pi+3H\pi+V_{,\varphi}=\frac1f\avg{\hat{E}_i\hat{B}_i}.
 \label{eq:momentum}
\end{equation}
The gauge force therefore acts on the momentum in the usual way, while the conversion from momentum to velocity is model dependent: $\partial\pi/\partial\dot\varphi=D$.
This is the sense in which $D$ measures the axion inertia.
It controls the response to a burst of gauge production as well as to a change in the potential slope.

The slow-roll solution at weak backreaction illustrates the dependence on the model parameters and the potential slope.
For $\dot\varphi>0$ and $V_{,\varphi}<0$, one obtains
\begin{equation}
 \dot\varphi_{\rm SR}=\left[
 \frac{2^{\alpha-1}M^{\alpha-1}|V_{,\varphi}|}{3\alpha H}
 \right]^{1/(2\alpha-1)},\qquad
 \xi_{\rm SR}=\frac{\dot\varphi_{\rm SR}}{2Hf}.
 \label{eq:sr}
\end{equation}
At fixed potential slope, Hubble rate and gauge coupling, decreasing $M$ reduces both the slow-roll velocity and $\xi_{\rm SR}$, even though it increases the inertia at a given velocity.
At a prescribed $\dot\varphi$ and $H$, the slope needed to sustain the motion is $|V_{,\varphi}|\simeq3HK_{,1}\dot\varphi$.
In a regime with $K_{,1}>1$, it is larger than in the canonical theory.
Similarly, a stronger gauge coupling can compensate for a smaller velocity in the production parameter $\xi$.
These effects explain why the parameter region of interest need not coincide with the canonical scan region used in Ref.~\cite{Barbon:2025wjl}.

The weaker dependence of the inflaton speed on the potential slope also affects the end of the production stage. In Ref.~\cite{Barbon:2025wjl}, the potential has a steep intermediate region followed by a shallow final branch, chosen so that gauge production becomes negligible after the intermediate stage.
For the power-law kinetic term, the weak-backreaction slow-roll relation gives, at fixed $\alpha$, $M$ and $f$,
\begin{equation}
 \xi_{\rm SR}\propto
 |V_{,\varphi}|^{1/(2\alpha-1)}H^{-2\alpha/(2\alpha-1)}.
 \label{eq:tail-scaling}
\end{equation}
For $\alpha>1$, reducing the slope by a given factor lowers the inflaton speed less strongly than in the canonical theory.
A decreasing Hubble rate can further counteract the reduction of $\xi$.
To keep gauge production localized in the intermediate region for the non-canonical benchmarks, we choose a shallower final branch than in the potential of Ref.~\cite{Barbon:2025wjl}.
We use this same final slope in both the canonical and non-canonical scans of Sec.~\ref{sec:scan}.

\subsection{Sourced scalar and tensor perturbations}

The scalar normalization makes the difference between the scalar and tensor responses explicit~\cite{Garriga:1999vw,Kume:2025lvz}.
Following Ref.~\cite{Barbon:2025wjl}, we treat the contributions of scalar metric perturbations to the inflaton fluctuations as subleading. We therefore retain only the direct Chern--Simons source and neglect metric corrections to the scalar Green function.\footnote{For a derivation including the scalar metric perturbations for a canonical inflaton coupled to gauge fields, see Ref.~\cite{Durrer:2024ibi}.
The single-field slow-roll result of Ref.~\cite{Kume:2025lvz} gives an indication of the size of the omitted source, although it assumes constant $\xi$.
The interference between the direct and gravitationally mediated sources scales as $q\equiv\epsilon_\varphi/c_s^2$ relative to the direct contribution to the scalar power, while the purely gravitational contribution scales as $q^2$. Here $\epsilon_\varphi\equiv X K_{,1}/(\Mpl^2 H^2)$.
At a representative point near the gradient boundary of our $\alpha=3$ scan, $q$ reaches $0.27$ during gauge production, with $\xi=5.22$ at that time.
For these parameters, Eq.~(A.5) of Ref.~\cite{Kume:2025lvz} gives a sourced curvature power about $4\%$ smaller than for the direct source alone.}
In this approximation, the quadratic action for the classical scalar perturbation is
\begin{equation}
 S_\phi^{(2)}=\frac12\int\dd\tau\,\dd^3x\,a^2
 \left[D\delta\phi'^2-K_{,1}(\partial\delta\phi)^2
 -a^2V_{,\varphi\varphi}\delta\phi^2\right].
 \label{eq:scalar-action}
\end{equation}
This approximation isolates the direct axion--gauge interaction that dominates the sourced scalar response in the regime considered here.
After quantization, we introduce the canonical Fourier operator $\hat Q_\phi$ through
\begin{equation}
 \widehat{\delta\phi}(\tau,\vec{x})
 =\frac1{z_\phi(\tau)}
 \int\frac{\dd^3k}{(2\pi)^{3/2}}\,
 e^{i\vec{k}\cdot\vec{x}}\hat Q_\phi(\tau,\vec{k}),
 \qquad z_\phi=\frac{a\sqrt{K_{,1}}}{\cs}=a\sqrt D.
 \label{eq:scalar-decomposition}
\end{equation}
Its equation, including the direct Chern--Simons source, is
\begin{align}
 \hat Q_\phi''(\tau,\vec{k})+
 \left(\cs^2k^2-\mathcal M_\phi^2\right)\hat Q_\phi(\tau,\vec{k})
 &=\hat{\mathcal S}_\phi(\tau,\vec{k}),
 \label{eq:scalar-source}\\
 \mathcal M_\phi^2&=\frac{z_\phi''}{z_\phi}
 -\frac{a^2V_{,\varphi\varphi}}D .
 \label{eq:scalar-mass}
\end{align}
We compute the scalar Green function numerically on the backreacted background.
In this calculation, the effective mass $\mathcal M_\phi^2$ is evaluated with its full time dependence, without a slow-roll expansion.

For tensor perturbations, we use the decomposition
\begin{equation}
 \hat h_{ij}(\tau,\vec{x})=\frac{2}{a\Mpl}
 \int\frac{\dd^3k}{(2\pi)^{3/2}}\,
 e^{i\vec{k}\cdot\vec{x}}
 \sum_{\lambda=\pm}\Pi^*_{ij,\lambda}(\hat{k})
 \hat Q_\lambda(\tau,\vec{k}),
 \label{eq:tensor-decomposition}
\end{equation}
where $\Pi^*_{ij,\lambda}=\epsilon_{i,\lambda}\epsilon_{j,\lambda}$ and $\Pi_{ij,\lambda}\Pi^*_{ij,\lambda'}=\delta_{\lambda\lambda'}$.
Thus the tensor amplitude per helicity is $\hat h_\lambda=2\hat Q_\lambda/(a\Mpl)$.
The tensor equation is
\begin{equation}
 \hat Q_\lambda''(\tau,\vec{k})+
 \left(k^2-\frac{a''}a\right)\hat Q_\lambda(\tau,\vec{k})
 =\hat{\mathcal S}_\lambda(\tau,\vec{k}).
 \label{eq:tensor-source}
\end{equation}
Following Ref.~\cite{Barbon:2025wjl}, we write the source operators explicitly as
\begin{align}
 \hat{\mathcal S}_\phi(\tau,\vec{k})
 &=\frac{\cs}{\sqrt{K_{,1}}}\frac{a^3}{f}
 \int\frac{\dd^3x}{(2\pi)^{3/2}}\,
 e^{-i\vec{k}\cdot\vec{x}}\,\hat E_i\hat B_i,
 \label{eq:scalar-source-operator}\\
 \hat{\mathcal S}_\lambda(\tau,\vec{k})
 &=-\frac{a^3}{\Mpl}\Pi_{ij,\lambda}
 \int\frac{\dd^3x}{(2\pi)^{3/2}}\,
 e^{-i\vec{k}\cdot\vec{x}}
 (\hat E_i\hat E_j+\hat B_i\hat B_j).
 \label{eq:tensor-source-operator}
\end{align}
Note that the tensor source has no direct $D^{-1/2}$ factor.
The scalar source in Eq.~\eqref{eq:scalar-source-operator}, by contrast, is reduced by this normalization, and converting $\hat Q_\phi$ back to $\widehat{\delta\phi}$ supplies a further $D^{-1/2}$.
The scalar propagator also depends on $\cs$ and on the background.
These factors explain the tendency toward suppressed scalar production~\cite{Kume:2025lvz}.

We separate each solution into a vacuum part and a sourced part, $\hat Q_I=\hat Q_{I,v}+\hat Q_{I,s}$, with $I=\phi,+,-$.
The vacuum part solves the homogeneous perturbation equation with adiabatic initial conditions.
The sourced part is given by
\begin{equation}
 \hat Q_{I,s}(\tau,\vec{k})=
 \int_{\tau_i}^{\tau}\dd\tau'\,
 G_{I,k}(\tau,\tau')\hat{\mathcal S}_I(\tau',\vec{k}),
 \qquad I=\phi,+,- .
 \label{eq:retarded}
\end{equation}
Here $G_{I,k}$ is the retarded Green function for the corresponding linear perturbation equation; for applications to scalar inverse decay and to GWs sourced by a transiently rolling spectator axion, see Refs.~\cite{Barnaby:2011vw} and~\cite{Namba:2015gja}, respectively.
The source correlators are constructed from the numerically evolved gauge mode functions $A_\lambda$ and the vacuum contractions of the creation and annihilation operators.
The finite duration of production and the delayed scalar response are therefore retained in both spectra.

Following Ref.~\cite{Barbon:2025wjl}, we define the dimensionless sourced correlators using $\hat Q_I/a$ for both scalars and tensors:
\begin{equation}
 \left\langle
 \frac{\hat Q_{I,s}(\tau,\vec{k})}{a(\tau)}
 \frac{\hat Q_{J,s}(\tau,\vec{k}')}{a(\tau)}
 \right\rangle'
 =\frac{2\pi^2\Mpl^2}{k^3}\,
 \mathcal C_I^{(0)}(\tau,k)\,\delta_{IJ}.
 \label{eq:correlators}
\end{equation}
Here $I,J=\phi,+,-$, and statistical isotropy makes the correlator diagonal in these indices.
The brackets denote the same initial-vacuum expectation value as above; the prime removes only the overall momentum-conserving factor $\delta^{(3)}(\vec{k}+\vec{k}')$.
Since $\widehat{\delta\phi}_{s,\vec{k}}=\hat Q_{\phi,s}/(a\sqrt D)$, whereas $\hat h_{\lambda,s}=2\hat Q_{\lambda,s}/(a\Mpl)$, the sourced powers are
\begin{align}
 P_{\delta\phi,s}(\tau,k)
 &\equiv\frac{k^3}{2\pi^2}
 \avg{\widehat{\delta\phi}_{s,\vec{k}}
       \widehat{\delta\phi}_{s,\vec{k}'}}'
 =\frac{\Mpl^2}{D}\mathcal C_\phi^{(0)}(\tau,k),
 \label{eq:scalar-power}\\
 P_{\lambda,s}(\tau,k)
 &\equiv\frac{k^3}{2\pi^2}
 \avg{\hat h_{\lambda,s}(\tau,\vec{k})
       \hat h_{\lambda,s}(\tau,\vec{k}')}'
 =4\mathcal C_\lambda^{(0)}(\tau,k).
 \label{eq:tensor-power}
\end{align}

\subsection{The gradient criterion and the present-day GW signal}

We characterize scalar inhomogeneities by the positive gradient measure
\begin{equation}
 \rhog\equiv\frac{D}{2a^2}
 \avg{\partial_i\widehat{\delta\phi}_s\,
       \partial_i\widehat{\delta\phi}_s},\qquad
 \Rgrad(N)\equiv\frac{\rhog(N)}{\rhok(N)},\qquad
 \Rmax\equiv\max_N\Rgrad(N).
 \label{eq:gradient}
\end{equation}
This measure quantifies the magnitude of the gradient-induced correction to the local kinetic density.
For the power-law theory it simplifies to
\begin{equation}
 \Rgrad=\alpha\,
 \frac{\avg{\partial_i\widehat{\delta\phi}_s\,
             \partial_i\widehat{\delta\phi}_s}}{a^2\dot\varphi^2}.
 \label{eq:gradient-powerlaw}
\end{equation}
It reduces to the usual gradient-to-kinetic energy ratio in the canonical limit.
As shown in App.~\ref{app:gradient}, for the power-law models considered here, $\Rgrad$ also bounds the relative size of the explicit gradient corrections to the scalar density, enthalpy density and momentum entering the background equations.
Motivated by the canonical studies discussed in Sec.~\ref{sec:intro}, we adopt $\Rmax=0.05$ as our main reference level and also report results for the less restrictive choice $\Rmax=0.10$.
Following Ref.~\cite{Barbon:2025wjl}, we are interested in the order of magnitude of the GW signal rather than a precision determination of its amplitude.
These reference levels provide a common basis for comparison and should not be interpreted as estimates of the fractional error in the GW spectrum.

In terms of the scalar correlator in Eq.~\eqref{eq:correlators},
\begin{equation}
 \rhog(N)=\frac{\Mpl^2}{2a(N)^2}
 \int\dd\ln k\,k^2\mathcal C_\phi^{(0)}(N,k).
 \label{eq:gradient-spectrum}
\end{equation}
The factor $D$ in Eq.~\eqref{eq:gradient} cancels the $D^{-1}$ relating $\mathcal C_\phi^{(0)}$ to the scalar field power.
The gradient maximum need not coincide with the peak gauge energy.
In particular, a delayed scalar response can overlap with a decrease in $\rhok$ after a production burst.
Both the numerator and the denominator of Eq.~\eqref{eq:gradient} must therefore be evolved.

The total sourced tensor power is $P_{T,s}=\sum_\lambda P_{\lambda,s} =4\sum_\lambda\mathcal C_\lambda^{(0)}$, including both helicities.
It is evaluated at the common inflationary endpoint $N_{\rm end}=60$.
The source integral in Eq.~\eqref{eq:retarded} extends to this endpoint, including for points that exceed the gradient reference levels.
To obtain the present signal, we adopt the radiation-era transfer convention of Ref.~\cite{Barbon:2025wjl}.
At frequencies well above matter--radiation equality it gives
\begin{equation}
 \Omega_{\rm GW,0}(f_{\rm GW})h^2\simeq
 \frac{\Omega_{\rm rad,0}h^2}{24}\,
 P_{T,s}(k),\qquad
 f_{\rm GW}=\frac{k}{2\pi a_0},
 \label{eq:transfer}
\end{equation}
with $\Omega_{\rm rad,0}h^2/24\simeq1.74\times10^{-6}$.
Here $h$ is the reduced present Hubble parameter and $f_{\rm GW}$ is the present-day GW frequency.
The frequency conversion uses the instantaneous-reheating prescription of Ref.~\cite{Barbon:2025wjl} at the specified endpoint; for the dependence of the GW transfer on the subsequent thermal history, see Ref.~\cite{Watanabe:2006qe}.
All GW contours below refer to this present-day quantity.

\section{Matched trajectories comparison}\label{sec:comparison}

\subsection{Matched \texorpdfstring{$\xi(N)$}{xi(N)} before backreaction}\label{sec:matching}

A useful comparison starts with canonical and non-canonical backgrounds whose functions $\xi(N)$ are close when gauge backreaction is omitted.
The potentials are chosen to match the height, timing and duration of the central production episode.
This avoids attributing a difference in the backreacted evolution simply to a different initial production profile.

For the canonical reference, we use the piecewise potential family of Refs.~\cite{Garcia-Bellido:2023ser,Barbon:2025wjl}.
Its gently sloping initial polynomial branch is followed by a steeper linear region and a shallow linear tail.
Quadratic segments connect these branches, keeping the potential and its first derivative continuous.
The intermediate region drives the acceleration responsible for efficient gauge production, while the final branch provides a gradual exit from this stage.
Following Ref.~\cite{Barbon:2025wjl}, we introduce the dimensionless quantities
\begin{equation}
 \widetilde\varphi\equiv\frac{\varphi}{f},\qquad
 \widetilde V(\widetilde\varphi)\equiv\frac{V(f\widetilde\varphi)}{V_0},
 \qquad \widetilde f\equiv\frac f{\Mpl}.
 \label{eq:potential-variables}
\end{equation}
For both the canonical and non-canonical models, we fix the coupling to $1/\widetilde f=54.8$ and the initial potential energy to $V_0=7.28\times10^{-10}\Mpl^4$.
The canonical potential is given in Eq.~\eqref{eq:piecewise}, with the parameters specified in App.~\ref{app:matched-potential}.

The matched non-canonical example uses the same pure power-law kinetic family as the scans,
\begin{equation}
 K_{\rm can}(X)=X,\qquad
 K_{\rm nc}(X)=\frac{X^2}{M},\qquad
 \alpha=2,\quad \widetilde M=0.0015.
 \label{eq:matching-kinetic}
\end{equation}
For the non-canonical model, $D=6X/M$ and $\cs^2=1/3$.

We reconstruct the non-canonical potential so that, in the absence of gauge backreaction, it reproduces the canonical $\xi(N)$.
The reconstruction includes the initial branch, whose slope is adjusted consistently with the non-canonical kinetic function.
The Hubble rate is determined self-consistently by the non-canonical background equations; the construction is specified in App.~\ref{app:matched-potential}.
We then evolve both models without gauge backreaction, taking their initial velocities from the slow-roll relation~\eqref{eq:sr}, and verify the agreement of the resulting trajectories.
The two profiles have $\xi_{\rm max}\simeq6.566$ and agree to better than $4\times10^{-5}$ over $20\leq N\leq50$, without a shift in $N$.

The need to adjust the potential follows directly from the background equation.
Along a trial trajectory in the absence of gauge backreaction,
\begin{equation}
 V_{,\varphi}=-D\ddot\varphi-3HK_{,1}\dot\varphi.
 \label{eq:matching-force}
\end{equation}
Thus a prescribed velocity history requires a different driving force when the kinetic function changes.
Matching $\xi$ is a diagnostic construction, not a comparison at an identical potential.

\begin{figure}[tbp]
 \centering
 \includegraphics[width=\linewidth]{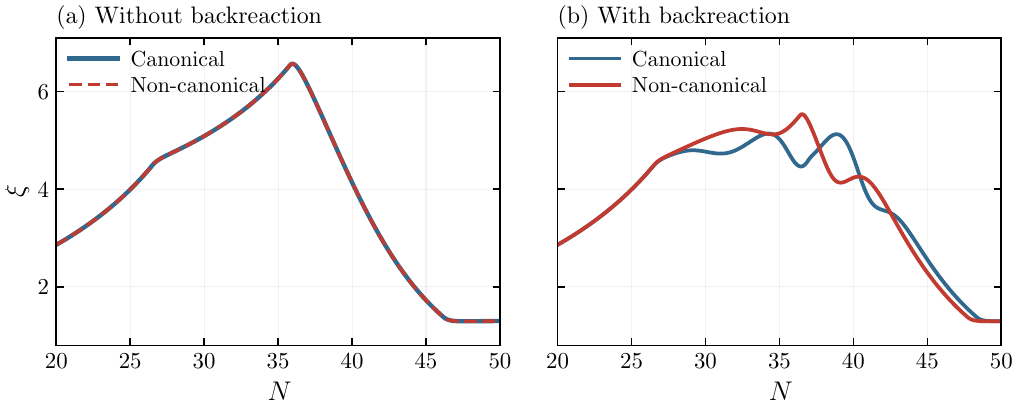}
\caption{Matched trajectories for the canonical model (blue) and the pure power-law model (red), at the common coupling value $1/\widetilde f=54.8$.
The non-canonical model has $\alpha=2$ and $\widetilde M=0.0015$.
Left: nearly coincident $\xi(N)$ profiles without gauge backreaction.
Right: the histories with homogeneous backreaction.
Restoring the gauge force produces different oscillatory responses despite the matched no-backreaction trajectories.
}
 \label{fig:matched}
\end{figure}

\subsection{Different backreacted histories}
Keeping the potential and initial conditions of each model fixed, we now include homogeneous gauge backreaction and solve the full time-dependent background and gauge-mode equations, as described in App.~\ref{app:numerics}.
The nearly coincident no-backreaction trajectories then develop markedly different responses, as shown in Fig.~\ref{fig:matched}.
The canonical model undergoes pronounced episodes of deceleration and renewed acceleration, whereas the non-canonical evolution has less pronounced oscillatory structure during the main production stage.
This behavior reflects the larger scalar inertia: as discussed around Eq.~\eqref{eq:momentum}, a given change in the force produces a smaller acceleration when $D$ is large.
The modified response changes the subsequent gauge amplification, which in turn feeds back on the inflaton motion.
In the example considered here, the resulting non-canonical trajectory sustains a larger $\xi$ over much of the main production interval.

\begin{figure}[tbp]
 \centering
 \includegraphics[width=\linewidth]{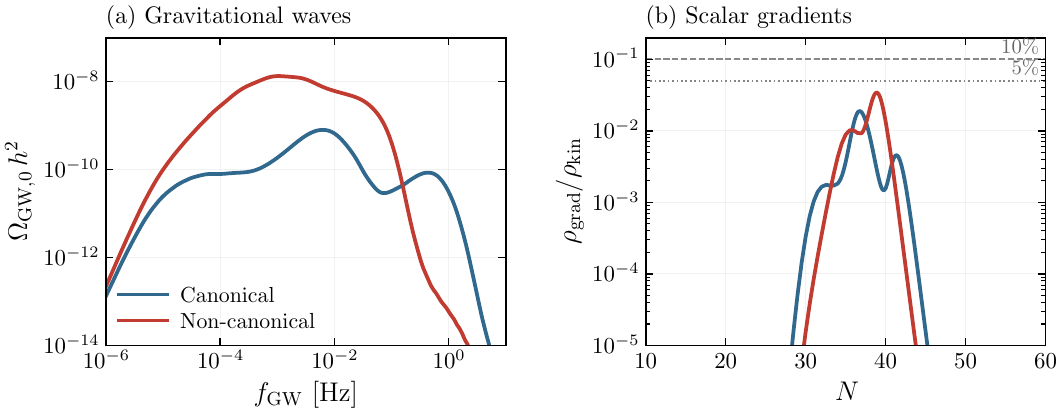}
\caption{GW spectra and scalar gradients for the matched models of figure~\ref{fig:matched}, with the same color convention.
Left: present-day GW spectra, summed over both helicities, evaluated at $N=60$ and transferred using Eq.~\eqref{eq:transfer}.
Right: the gradient-to-kinetic ratio, evaluated over $10\leq N\leq60$; horizontal lines mark $5\%$ and $10\%$.
The source integrals extend to $N=60$ in both theories.
Contributions before $N=10$ are negligible.
The larger NC tensor signal is obtained while both gradient maxima remain below $5\%$.}
 \label{fig:matched-observables}
\end{figure}

This change in the production history has a substantial effect on the GW signal, shown in Fig.~\ref{fig:matched-observables}.
The canonical spectrum retains several distinct features, while the non-canonical spectrum is dominated by a broad, substantially higher peak.
Under our instantaneous-reheating prescription, this broad peak lies at $f_{\rm GW}\simeq1\,\mathrm{mHz}$, in the frequency band targeted by LISA~\cite{Bartolo:2016ami,LISA:2024hlh}.
The peak amplitudes are $\Omega_{\rm GW,0}h^2=8.04\times10^{-10}$ and $1.34\times10^{-8}$ for the canonical and non-canonical models, respectively, corresponding to an enhancement by a factor of approximately $16.7$.

Crucially, this enhancement is accompanied by a much smaller increase in the scalar-gradient ratio.
Its maximum changes from $1.89\%$ to $3.42\%$, a factor of about $1.8$, and remains below $5\%$ in both models throughout the evolution to $N=60$.
Note that the later maximum of the non-canonical gradient ratio is driven mainly by the drop in the homogeneous kinetic energy as the axion slows down, rather than by a second, stronger burst of gauge production.

The kinetic term therefore affects the scalar--tensor relation in two complementary ways.
It modifies the background response and hence the gauge-production history, while the inertia factors in Eqs.~\eqref{eq:scalar-source-operator} and~\eqref{eq:scalar-decomposition} reduce the scalar response to a given gauge source.
There is no corresponding direct suppression of the tensor source.
The coupled non-canonical system can consequently produce a much larger GW signal while keeping scalar gradients at a comparable, perturbatively small level.

The matched-trajectory construction makes this result particularly informative.
The enhanced signal is obtained without prescribing a larger no-backreaction $\xi(N)$, but emerges when the different kinetic theories respond to gauge production.
This example therefore demonstrates that the favorable scalar--tensor relation of the non-canonical theory can persist when homogeneous backreaction substantially changes the inflaton evolution.

Having established this behavior for a matched pair, we now ask how broadly it occurs in parameter space.
At each gauge coupling, we vary the central slope of the potential separately in the canonical and non-canonical models and compare the largest present-day GW peak each can produce under the same bound on the scalar-gradient ratio.

\section{Gravitational waves under a common gradient bound}\label{sec:scan}

\subsection{Benchmark potentials and scan parameters}

For the power-law scans, we use the piecewise potential family introduced in Sec.~\ref{sec:matching}.
We vary the gauge coupling and the physical slope of the central linear region, parametrized by
\begin{equation}
 v'\equiv\frac{\Mpl}{V_0}V_{,\varphi}\big|_{\rm central}
       =\frac{c_5}{\widetilde f}.
 \label{eq:scan-variables}
\end{equation}
The two scan parameters are $1/\widetilde f$ and $|v'|$, with $v'<0$.
Here $c_5$ is the slope of the central linear segment of $\widetilde V$, defined in App.~\ref{app:potential}; thus $v'$ is the dimensionless physical slope, not $\dd\widetilde V/\dd\widetilde\varphi$.
The potential shape in physical field units is held fixed when varying $f$, apart from the central slope being scanned.
The initial normalization is $V_0=7.28\times10^{-10}\Mpl^4$, and the remaining potential parameters are given in App.~\ref{app:potential}.

We take $\alpha=2$, $\widetilde M=0.003$ as our reference benchmark (Table~\ref{tab:models}).
Lowering $\widetilde M$ to $0.0022$ at fixed $\alpha$ varies the kinetic normalization at the same sound speed, while raising $\alpha$ to $3$ at fixed $\widetilde M$ changes both the sound speed and the velocity dependence of the inertia.
For the canonical comparison we set $K=X$ and scan the same potential family, including the same physical branch locations and final slope; its central slope is varied independently of the non-canonical scans.
In each case the initial velocity satisfies the native slow-roll relation~\eqref{eq:sr}, with $H_0\simeq\sqrt{V_0/(3\Mpl^2)}$.

At fixed potential and gauge coupling, even a modest change in $\widetilde M$ can substantially affect gauge production: its strength is sensitive to the inflaton velocity, while its timing depends on how rapidly the field traverses the production region.
For $\alpha=2$, we therefore choose two nearby values, $\widetilde M=0.0022$ and $0.003$, for which appreciable gauge production and large inflaton inertia occur over overlapping ranges of the coupling and central slope.
The scale of these values follows from Eq.~\eqref{eq:sr}: for $1/\widetilde f\simeq50$ and $|v'|\simeq0.3$, attaining $\xi\simeq5$ on the central branch requires $\widetilde M$ of order a few times $10^{-3}$ in the weak-backreaction estimate.
At the same potential and coupling, a much smaller $\widetilde M$ slows the passage through the production region and can prevent the inflaton from reaching the final branch by $N=60$.
A substantially larger $\widetilde M$ instead allows the inflaton to roll faster before backreaction sets in and thus amplifies the gauge field more strongly.
The resulting gauge force can brake the inflaton so sharply that $D=6X/M$, the coefficient of $\ddot\varphi$ in Eq.~\eqref{eq:phi-background}, becomes very small; in such cases our numerical integrator can fail to resolve the subsequent evolution at the required accuracy.

\begin{table}[tbp]
 \centering
 \begin{tabular}{ccccc}
 \toprule
 $\alpha$ & $\widetilde M=M/V_0$ & $\cs^2$
 & $1/\widetilde f$ & $|v'|$\\
 \midrule
 $2$ & $0.0030$ & $1/3$ & $36$--$60$ & $0.26$--$0.3275$\\
 $2$ & $0.0022$ & $1/3$ & $40$--$66$ & $0.26$--$0.35$\\
 $3$ & $0.0030$ & $1/5$ & $39$--$60$ & $0.26$--$0.32$\\
 \bottomrule
 \end{tabular}
\caption{Non-canonical benchmarks and parameter ranges displayed in the two-dimensional maps (Figs.~\ref{fig:scans} and~\ref{fig:additional-scans}).
The kinetic normalization $\widetilde M=M/V_0$ is dimensionless, whereas $M$ in Eq.~\eqref{eq:powerlaw} has mass dimension four.}
 \label{tab:models}
\end{table}

We choose a common final slope
\begin{equation}
 v'_{\rm tail}\equiv\frac{\Mpl}{V_0}V_{,\varphi}\big|_{\rm tail}
 =\frac{c_6}{\widetilde f}=-0.0062928,
 \label{eq:tail-value}
\end{equation}
equal to $0.3$ times the reference tail slope.
This choice keeps late gauge production subdominant in the region used for the gradient comparison, without changing the initial branch or the central linear segment.
Changing the tail does modify the final connecting region, where the last production episode can still be active.
The final slope is fixed across each entire scan, rather than chosen separately at individual points.

The finite endpoint $N_{\rm end}=60$ specifies the conversion to present-day frequencies.
The final branch provides an interval in which the source becomes small before this endpoint; an explicit model of reheating is not needed to compare the production dynamics studied here.

\subsection{A reference scan: \texorpdfstring{$\alpha=2$, $\widetilde M=0.003$}{alpha = 2, M-tilde = 0.003}}

\begin{figure}[tbp]
 \centering
 \includegraphics[width=0.84\linewidth]{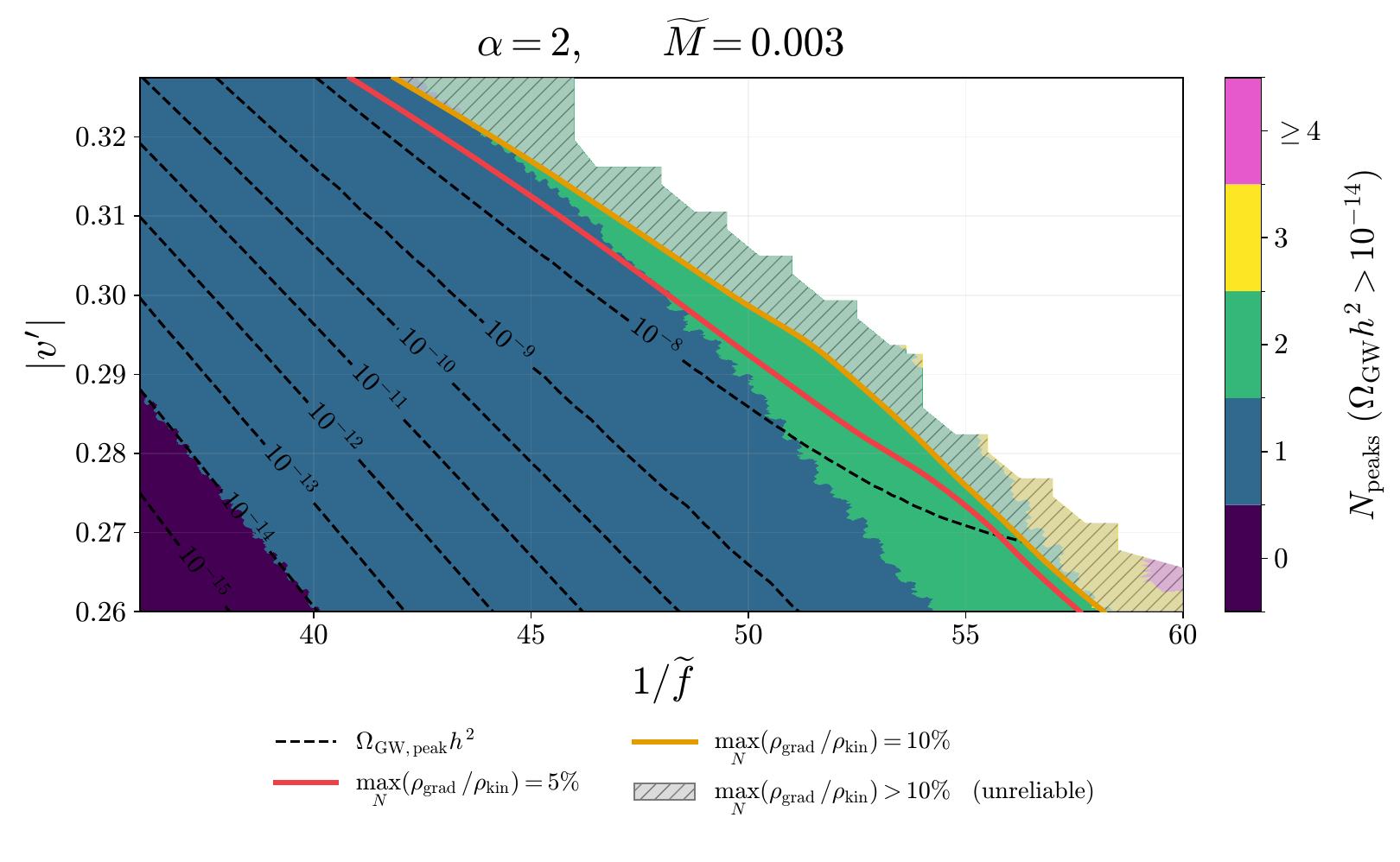}
 \caption{Reference scan for $\alpha=2$ and $\widetilde M=0.003$.
 Colors count spectral peaks above $\Omega_{\rm GW,0}h^2=10^{-14}$; black dashed contours give the amplitude of the highest peak.
 The red and orange curves mark $\Rmax=0.05$ and $0.10$, respectively.
 Hatching indicates $\Rmax>0.10$; unevaluated or unresolved regions are left unclassified.}
 \label{fig:scans}
\end{figure}

Figure~\ref{fig:scans} shows how the tensor signal and the scalar gradients vary across the parameter plane for our reference benchmark.
At each point we record the maximum gradient ratio $\Rmax$ of Eq.~\eqref{eq:gradient} and the largest peak of the present-day GW spectrum,
\begin{equation}
 \Omega_{\rm GW,peak}h^2\equiv\max_{f_{\rm GW}}\left[\Omega_{\rm GW,0}(f_{\rm GW})h^2\right].
 \label{eq:omega-peak}
\end{equation}
Increasing the central slope at fixed coupling generally strengthens gauge production.
At first the spectrum develops a single appreciable peak; successive bursts of production can give rise to additional peaks.
The dashed $10^{-8}$ contour extends to the low-gradient side of the red curve: the dominant GW peak can therefore reach this amplitude while $\Rgrad$ stays below $5\%$ throughout the evolution.
For comparison, the highest amplitude contour shown in the canonical single-field scan of Fig.~7 of Ref.~\cite{Barbon:2025wjl} is $\Omega_{\rm GW,peak}h^2=10^{-9.2}$.
As in the matched example of Sec.~\ref{sec:comparison}, a stronger signal need not have more peaks. Every sampled point in this reference scan with $\Omega_{\rm GW,peak}h^2\geq10^{-8}$ and $\Rmax\leq0.05$ has only one or two peaks above the common counting threshold of $10^{-14}$.

We refine the sampling near changes in the number of peaks and near the gradient boundaries.
The scalar calculation follows both production and relaxation up to $N=60$. At selected points near the boundaries, we reduce the observation spacing from $\Delta N=0.25$ to $0.125$ to resolve narrow maxima.
The contours are smoothed for display only.
The corresponding maps for the other two benchmarks are given in App.~\ref{app:scan-maps}.

\subsection{The GW amplitude at a common gradient bound}\label{sec:gw-envelope}

A vertical slice through Fig.~\ref{fig:scans} answers a question that can be asked of any of the kinetic models: at a given gauge coupling, how strong a GW signal can be obtained without exceeding the same gradient bound?
At fixed $\widetilde f$, we define the envelope by maximizing over the range of central slopes probed at that coupling:
\begin{equation}
 \Omega_{\rm GW,max}(\widetilde f;r)h^2\equiv
 \max_{\substack{|v'|\\ \Rmax(\widetilde f,|v'|)\leq r}}
 \left[\Omega_{\rm GW,peak}(\widetilde f,|v'|)h^2\right].
 \label{eq:fixed-coupling-envelope}
\end{equation}
The maximizing slope need not be the same in different models, nor need it lie exactly on the gradient boundary.
We estimate the maximum from the calculated spectra, locally interpolating the logarithm of the GW peak amplitude and using the higher-resolution scalar results to locate the cut where available.
We supplement the maps with additional slopes where necessary to bracket the cut, rather than extrapolating the displayed contours.

\begin{figure}[tbp]
 \centering
 \includegraphics[width=0.85\linewidth]{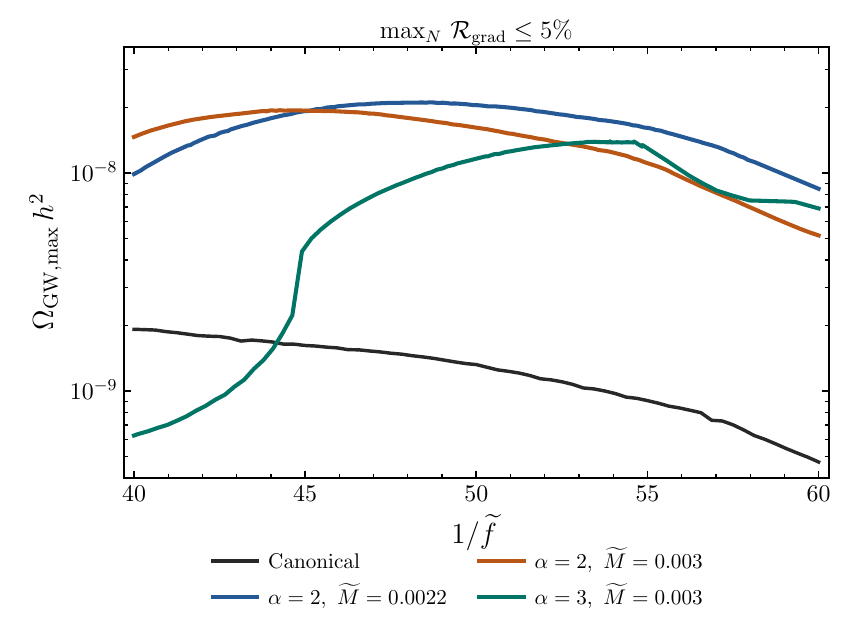}
 \caption{Largest present-day GW peak compatible with $\Rmax\leq0.05$, $\Omega_{\rm GW,max}(\widetilde f;0.05)h^2$, plotted against the inverse coupling scale $1/\widetilde f$.
 The canonical model and the three power-law benchmarks share the same potential family, including its initial normalization, branch locations and final slope; the central slope is varied separately for each curve.}
 \label{fig:envelope-grad5}
\end{figure}

Figure~\ref{fig:envelope-grad5} gives the comparison for $r=0.05$.
At $1/\widetilde f=50$, for example, the canonical envelope is $1.32\times10^{-9}$, whereas the $\alpha=2$, $\widetilde M=0.003$ benchmark reaches $1.62\times10^{-8}$: an enhancement by a factor of about twelve at the same coupling and gradient bound.
All three non-canonical benchmarks reach amplitudes of order $10^{-8}$, although not at the same coupling. 
These large signals are also nearly maximally chiral.
Defining the degree of circular polarization of the sourced GWs as
\begin{equation}
 \Pi(k)\equiv
 \frac{P_{+,s}(k)-P_{-,s}(k)}
      {P_{+,s}(k)+P_{-,s}(k)},
 \label{eq:chirality}
\end{equation}
we find $|\Pi|>0.99$ at the dominant peak in representative examples with $\Omega_{\rm GW,peak}h^2>10^{-8}$ and $\Rmax<0.05$ for each of the three power-law benchmarks.

The enhancement is, however, not uniform: at $1/\widetilde f=40$ the $\alpha=3$ curve lies below the canonical one.
We now examine why the two $\alpha=2$ envelopes peak at different couplings but reach similar amplitudes, and why increasing $\alpha$ at fixed $\widetilde M$ does not raise the envelope uniformly despite the smaller sound speed.

The two $\alpha=2$ curves show what changes when the kinetic normalization is varied at fixed sound speed.
Lowering $\widetilde M$ from $0.003$ to $0.0022$ moves the maximum from $1/\widetilde f\simeq44$ to $48$, but only changes its height from about $1.9\times10^{-8}$ to $2.1\times10^{-8}$.
To understand the displacement, consider the homogeneous field in units of $f$, $\widetilde\varphi=\varphi/f$, for which $\xi=\dot{\widetilde\varphi}/(2H)$.
In these units the kinetic function is $K=(f^{2\alpha}/M^{\alpha-1})(\dot{\widetilde\varphi}^{\,2}/2)^\alpha$.
At fixed $\alpha$, a change in $M$ can thus be offset in the kinetic term by moving along $1/\widetilde f\propto\widetilde M^{-(\alpha-1)/(2\alpha)}$.
For the two $\alpha=2$ benchmarks this gives an $8\%$ shift towards stronger coupling, close to the observed displacement.
Varying the central slope also allows the driving force $fV_{,\varphi}$ in these field units to be comparable.
This explains why the optimized amplitudes can be close even when the signals at identical coupling and slope differ strongly; it is not an exact rescaling of the potential, whose branch locations are fixed in physical field units.

At fixed $\widetilde M=0.003$, raising $\alpha$ from $2$ to $3$ lowers $\cs^2$ from $1/3$ to $1/5$.
For a given history of gauge production, a smaller sound speed can suppress the scalar response~\cite{Kume:2025lvz}.
Here, however, the production history itself changes.
To see this at weak coupling, first compare the two backgrounds in the same potential, with $1/\widetilde f=40$ and $|v'|=0.33011$.
By the end of the central branch, while the gauge force is still negligible in both models, the $\alpha=3$ inflaton has nearly twice the inertia of the $\alpha=2$ inflaton and has reached a smaller $\xi$ ($3.94$ rather than $4.58$).
In both models, $\xi$ continues to grow even after the inflaton starts to decelerate, since the fractional decrease in $H$ initially exceeds that in $\dot\varphi$.
For $\alpha=3$, this growth persists longer, but $\xi$ reaches a lower maximum ($5.10$ rather than $5.42$).
Gauge production is therefore weaker but occurs later along the potential.
Indeed, although the peak gauge energy density is about eight times smaller for $\alpha=3$, it is nearly twice as large by the time the inflaton enters the shallow final branch.

This difference in timing persists when we choose the central slope separately in each model so that the maximum gradient ratio is just below $5\%$, keeping $1/\widetilde f=40$.
For $\alpha=2$, the gauge energy density peaks about $2.6$ e-folds before the inflaton enters the shallow tail; for $\alpha=3$, it peaks only half an e-fold before entry.
In the latter case the gauge fields are still braking the inflaton as the potential flattens.
The resulting deceleration reduces both the background velocity and the inertia $D\propto\dot\varphi^{2\alpha-2}$.
The scalar gradients continue to grow during this stage, while the decreasing background velocity further enhances $\Rgrad$.
The gradient ratio therefore approaches the $5\%$ bound on the tail even though the GW signal is relatively weak.

As the coupling increases, the main burst of gauge production peaks earlier relative to entry into the shallow branch, and the $\alpha=3$ model can sustain a stronger GW signal at the same gradient bound.
Near $1/\widetilde f\simeq55$, however, a second, weaker burst occurs shortly before the inflaton enters the shallow branch, and the ensuing deceleration produces a second maximum in $\Rgrad$.
At fixed $|v'|=0.290$, increasing $1/\widetilde f$ from $54.73$ to $54.90$ shifts the global maximum of $\Rgrad$ from the first episode to the second: $\Rmax$ rises from $4.8\%$ to $11.3\%$, while the dominant GW peak grows by only $4\%$.
The $5\%$ bound therefore selects a shallower central slope, and the GW envelope turns down even though the GW signal at fixed slope continues to grow over this interval.

Despite this downturn, the $\alpha=3$ envelope lies above the $\alpha=2$ envelope at the same $\widetilde M=0.003$ from $1/\widetilde f\simeq53$ to the upper end of our scan at $1/\widetilde f=60$.
For example, at $1/\widetilde f=58.125$ and $|v'|=0.26$, increasing $\alpha$ from $2$ to $3$ reduces the GW peak by a factor of about two, whereas $\Rmax$ falls from $9.1\%$ to $0.76\%$.
In both runs $\Rgrad$ peaks more than three e-folds before the inflaton enters the shallow tail, so the difference at this slope is already present before deceleration on the tail can affect the ratio.
The much larger reduction in $\Rmax$ than in the GW peak is consistent with the weaker scalar response expected at smaller sound speed~\cite{Kume:2025lvz}.
Starting from this common slope, the $\alpha=2$ model must move to a shallower slope to satisfy the $5\%$ bound, whereas the $\alpha=3$ model can move to a steeper slope and attain a larger GW signal without exceeding it.

Taken together, these results illustrate why a smaller sound speed does not necessarily lead to a larger GW signal at a fixed gradient bound.
The same inertia that suppresses the scalar response to the gauge source also makes the homogeneous inflaton less responsive to the potential force.
It can therefore delay efficient gauge production until the potential begins to flatten, while the subsequent deceleration can rapidly reduce the inertia itself.
The attainable GW amplitude consequently depends on the interplay between the kinetic function and the shape of the potential.

\section{Discussion and conclusions}\label{sec:discussion}

Efficient gauge production need not invalidate the assumption of a homogeneous inflaton.
We have found that, even when the gauge fields appreciably slow the inflaton, a non-canonical axion can produce a substantially stronger GW signal than a canonical one at a comparable level of inflaton gradients.
In the weak-backreaction regime, a reduced sound speed can suppress the scalar response to a given gauge source~\cite{Kume:2025lvz}.
Once backreaction becomes appreciable, the kinetic term also changes the motion of the axion and hence the gauge source itself.
Our matched example illustrates the importance of this second effect.
Although the two models have nearly identical $\xi(N)$ in the absence of backreaction, the gauge force induces pronounced oscillations in the canonical trajectory and much milder ones in the non-canonical trajectory.
The latter gives a broad GW peak about seventeen times higher than the largest canonical peak, while the maximum gradient ratio increases from $1.89\%$ to $3.42\%$.

The scans show that this enhancement is not peculiar to the matched example.
At $1/\widetilde f=50$, the $\alpha=2$, $\widetilde M=0.003$ benchmark reaches a GW amplitude about twelve times the canonical maximum at the same coupling and under the same $5\%$ gradient bound.
At $\alpha=2$, changing $\widetilde M$ shifts the coupling at which the envelope peaks while leaving its height nearly unchanged.
Increasing $\alpha$ at fixed $\widetilde M=0.003$, however, does not lead to a systematic enhancement of the GW signal despite the smaller scalar sound speed.
The $\alpha=3$ envelope falls below the $\alpha=2$ one at weak coupling and overtakes it towards the strong-coupling end of the scan.

These results illustrate two complementary consequences of a large inflaton inertia.
In the matched example, it reduces the deceleration induced by the gauge fields, allowing the inflaton to sustain a larger $\xi$ during the main production stage.
The same inertia, however, also reduces the acceleration induced by the potential.
For the potentials considered here, this delays efficient gauge production on the weak-coupling side of the $\alpha=3$ scan.
The gauge fields are then still braking the inflaton as it enters the shallow final branch, and the scalar gradients continue to grow as the background velocity decreases.
The gradient ratio can consequently approach the bound even when the GW signal is modest.
At stronger coupling, efficient production can occur earlier, and the suppression of scalar fluctuations relative to the tensor signal can instead allow a larger GW amplitude at the same gradient bound.
The relative timing of production and deceleration depends on the shape of the potential, so the largest signal compatible with small gradients cannot be inferred from the scalar sound speed alone.

Testing the homogeneous approximation only during the main burst would therefore miss cases in which the gradient ratio peaks as the inflaton slows down.
Requiring small gradients throughout the evolution still leaves examples in all three power-law benchmarks with present-day peak amplitudes $\Omega_{\rm GW,0}h^2\sim10^{-8}$.
In these examples, even during the subsequent deceleration, the explicit gradient corrections to the scalar density, enthalpy density and momentum examined in App.~\ref{app:gradient} remain at most a few percent.
This provides a consistency check on the homogeneous calculation in the very regime where the GW signal is of greatest observational interest.
A more direct test would be to compute how inflaton fluctuations modify the gauge force in these examples, extending the canonical analysis of Ref.~\cite{Domcke:2026fjo}.

The enhancement of the GW signal found in this work is particularly encouraging in view of its nearly maximal chirality.
Even when we require the inflaton gradients to remain small throughout the evolution, a non-canonical axion can produce a chiral GW background substantially stronger than that obtained in our canonical scan.
This provides a strong motivation to pursue measurements of the circular polarization of the stochastic GW background~\cite{Domcke:2019zls,Orlando:2020oko} as a probe of parity violation during inflation.

\acknowledgments

The author is particularly grateful to Marco Peloso for many insightful discussions throughout this project and for his valuable comments on the manuscript.
The author also thanks Federico Greco and Nadir Ijaz for helpful discussions on the numerical evaluation of the sourced inflaton perturbations, and Angelo Caravano for co-developing the Python code used in this work.

\appendix
\section{Benchmark potential}\label{app:potential}

Using the dimensionless field of Eq.~\eqref{eq:potential-variables}, we write the potential in the notation of Ref.~\cite{Barbon:2025wjl}:
\begin{equation}
 \widetilde V(\widetilde\varphi)=
 \begin{cases}
 1-\displaystyle\sum_{n=1}^4c_n
       (\widetilde\varphi-\widetilde\varphi_0)^n,
       &\widetilde\varphi_0\leq\widetilde\varphi\leq\widetilde\varphi_1,\\[4pt]
 p_1\widetilde\varphi^2+p_2\widetilde\varphi+p_3,
       &\widetilde\varphi_1\leq\widetilde\varphi\leq\widetilde\varphi_2,\\[2pt]
 c_5\widetilde\varphi+p_4,
       &\widetilde\varphi_2\leq\widetilde\varphi\leq\widetilde\varphi_3,\\[2pt]
 p_5\widetilde\varphi^2+p_6\widetilde\varphi+p_7,
       &\widetilde\varphi_3\leq\widetilde\varphi\leq\widetilde\varphi_4,\\[2pt]
 c_6\widetilde\varphi+p_8,
       &\widetilde\varphi\geq\widetilde\varphi_4 .
 \end{cases}
 \label{eq:piecewise}
\end{equation}
The eight coefficients $p_i$ are fixed by continuity of $\widetilde V$ and $\widetilde V_{,\widetilde\varphi}$ at the four junctions.
For the scan benchmarks, the potential parameters at the reference coupling $\widetilde f_{\rm ref}=1/57$ are
\begin{align}
 (\widetilde\varphi_0,\widetilde\varphi_1,\widetilde\varphi_2,
  \widetilde\varphi_3,\widetilde\varphi_4)_{\rm ref}
   &=(57,112,186,221,317),\label{eq:junctions}\\
 (c_1,c_2,c_3,c_4)_{\rm ref}
   &=(9.48\times10^{-4},\,2.39\times10^{-6},\,
      9.05\times10^{-9},\,3.97\times10^{-11}),\label{eq:initial-potential}\\
 c_{5,{\rm ref}}&=\widetilde f_{\rm ref}v',\qquad
 c_{6,{\rm ref}}=-1.104\times10^{-4},\nonumber\\
 \frac{V_0}{\Mpl^4}&=7.28\times10^{-10}.\label{eq:potential-inputs}
\end{align}
For these scans we take $c_{6,{\rm ref}}=-1.104\times10^{-4}$, which gives the common tail slope $v'_{\rm tail}=-0.0062928$ in Eq.~\eqref{eq:tail-value}.

When changing the gauge coupling, we retain the physical potential $V(\varphi)$ at fixed $v'$.
With $\kappa=\widetilde f/\widetilde f_{\rm ref}$, this is implemented by
\begin{equation}
 \widetilde\varphi_i=\frac{\widetilde\varphi_{i,{\rm ref}}}{\kappa},
 \qquad c_n=\kappa^n c_{n,{\rm ref}}\quad(n=1,\ldots,4),
 \qquad c_{5,6}=\kappa c_{5,6,{\rm ref}},
 \label{eq:coupling-rescaling}
\end{equation}
and by recomputing the continuity coefficients $p_i$.
Changing $c_6$ at fixed coupling leaves the entire potential at $\widetilde\varphi\leq\widetilde\varphi_3$ unchanged and modifies only the last connector and tail.
These parameters define the scan family; the reconstructed matched-trajectory potential in section~\ref{sec:comparison} is a separate construction.

\subsection{Matched-trajectory benchmark}\label{app:matched-potential}

For the matched example in Sec.~\ref{sec:comparison}, the canonical potential has the same piecewise form~\eqref{eq:piecewise} but a different set of parameters.
At the reference coupling $\widetilde f_{\rm ref}=1/57$, its junctions are $(\widetilde\varphi_0,\ldots,\widetilde\varphi_4)_{\rm ref}=(57,112,186,290,371)$, with the initial coefficients given in Eq.~\eqref{eq:initial-potential} and the two linear branches specified by $c_{5,{\rm ref}}=-0.1351/57$ and $c_{6,{\rm ref}}=-3.68\times10^{-4}$.
We use Eq.~\eqref{eq:coupling-rescaling} to express this potential at $1/\widetilde f=54.8$, the coupling used for both models in Sec.~\ref{sec:comparison}.
The physical slopes are unchanged by this rescaling: $v'=-0.1351$ in the central region and $v'_{\rm tail}=-0.020976$ on the final branch.
The scan benchmarks use a tail slope of only $30\%$ of this magnitude.

We reconstruct the non-canonical potential from the canonical no-backreaction trajectory rather than imposing the piecewise form of Eq.~\eqref{eq:piecewise}.
We take $p_0(N)\equiv\dd\widetilde\varphi/\dd N=2\xi_0(N)$ from the canonical solution and determine the Hubble rate from the non-canonical background equations.
Defining $\widetilde H\equiv\Mpl H/\sqrt{V_0}$ and $\widetilde X\equiv X/V_0$, the scalar-only equation for $K=X^2/M$ gives
\begin{equation}
 \frac{\dd\widetilde H^{-2}}{\dd N}
 =\frac{\widetilde f^4}{\widetilde M}\,p_0^4 .
 \label{eq:inverse-hubble}
\end{equation}
We integrate this equation with the initial Hubble rate fixed by the Friedmann constraint on the potential-dominated branch, with $\widetilde V(\widetilde\varphi(0))=1$.
The potential along the trajectory then follows from
\begin{equation}
 \widetilde V(N)=3\widetilde H^2-\frac{3\widetilde X^2}{\widetilde M},
 \qquad
 \widetilde X(N)=\frac12\widetilde f^2\widetilde H^2p_0^2 .
 \label{eq:inverse-potential}
\end{equation}
Since $\widetilde\varphi(N)$ is monotonic along the target trajectory, the pairs $(\widetilde\varphi(N),\widetilde V(N))$ specify the potential as a function of the field over the range traversed by the target trajectory.

For the numerical interpolation, we evaluate the slope at each tabulated field value directly from the homogeneous scalar equation,
\begin{equation}
 \widetilde V_{,\widetilde\varphi}
 =-\widetilde f^2\widetilde H^2
 \left[D\frac{\dd p_0}{\dd N}
 +\left(3K_{,1}+D\frac{\dd\ln\widetilde H}{\dd N}\right)p_0\right].
 \label{eq:inverse-slope}
\end{equation}
We construct a cubic Hermite interpolant from these values and slopes, so that the potential force in the background equation and the potential curvature in the scalar perturbation equation are obtained from the same function.
As an independent check, we evolve the non-canonical model in this potential without gauge backreaction, starting from its slow-roll initial condition, and verify that it reproduces the target $\xi_0(N)$ as reported in Sec.~\ref{sec:matching}.

For the non-canonical result in Fig.~\ref{fig:matched-observables}, we sample the scalar source at intervals of $\Delta N=0.05$ and evaluate the gradient ratio at intervals of $0.1$ for $37\leq N\leq41$, around its maximum, and $0.5$ elsewhere.
Refining the source-time and angular integrations changes the maximum gradient ratio from $3.21\%$ to $3.42\%$, while the GW peak amplitude changes by less than $0.1\%$.
In a separate check of the background evolution, doubling the number of momentum modes and refining the time integration changes $\xi$ by less than $8\times10^{-6}$ at common output times.

\section{Meaning of the gradient diagnostic}\label{app:gradient}

In the canonical analysis of Ref.~\cite{Barbon:2025wjl}, the gradient energy of the inflaton fluctuations is compared with the kinetic energy of the homogeneous inflaton.
We define
\begin{equation}
 G\equiv\frac{1}{a^2}
 \avg{\partial_i\widehat{\delta\phi}_s\,\partial_i\widehat{\delta\phi}_s},
 \qquad
 r_\nabla\equiv\frac{G}{\dot\varphi^2}.
\end{equation}
For a canonical inflaton, the spatial term in the quadratic Hamiltonian gives a gradient energy density $G/2$, so $r_\nabla$ is its ratio to the homogeneous kinetic energy density $X_0\equiv\dot\varphi^2/2$.
The same $G/2$ is precisely the scalar-gradient contribution omitted from the Friedmann equation~\eqref{eq:friedmann} when the inflaton is taken to be homogeneous.
The energy ratio therefore measures the size of a term neglected in the background evolution relative to the kinetic term retained in that equation.
In the canonical theory, Ref.~\cite{Domcke:2023tnn} compared a perturbative treatment of axion gradients with lattice evolution to assess departures from homogeneous backreaction.
A complementary test, carried out in Ref.~\cite{Domcke:2026fjo}, is to compute how inflaton inhomogeneities modify the gauge backreaction on the homogeneous axion; related perturbativity tests compare loop corrections with the leading gauge-field correlator~\cite{Ferreira:2015omg,Peloso:2016gqs}.

For a non-canonical inflaton, $r_\nabla$ still compares spatial and temporal derivatives, but the gradient energy in the quadratic Hamiltonian need not equal the gradient correction to the scalar density in the Friedmann equation.
Moreover, the scalar density, pressure and momentum entering Eqs.~\eqref{eq:friedmann}--\eqref{eq:phi-background} respond differently to the same gradients.
We consider first the Hamiltonian. By Eq.~\eqref{eq:scalar-action}, its gradient term contributes $K_{,1}G/2$ per unit physical volume, giving
\begin{equation}
 \mathcal R_H\equiv\frac{K_{,1}G}{2\rhok}
 =\frac{\alpha}{2\alpha-1}\,r_\nabla,
\end{equation}
where the last equality holds for the power law~\eqref{eq:powerlaw}.
Thus $\mathcal R_H$ is only $2/3$ of the derivative ratio for $\alpha=2$, and $3/5$ for $\alpha=3$.

The terms omitted from the background equations, however, need not be this small.
To see this, let $\delta_\nabla Q$ denote the contribution proportional to $G$ in the mean of $Q$, keeping the local time derivative $\dot\phi$ fixed on FLRW time slices.
Then $\delta_\nabla X=-G/2$.
The Friedmann equation~\eqref{eq:friedmann} is sourced by the scalar density $\rho_\phi=T_{tt}$, and Eq.~\eqref{eq:hdot} by $(\rho_\phi+p_\phi)/2$, where $p_\phi=T^i{}_i/3$ is the isotropic pressure.
In the inflaton equation~\eqref{eq:phi-background}, it is useful to consider the momentum $\pi=K_{,1}\dot\phi$ that enters Eq.~\eqref{eq:momentum}.
Expanding $T_{\mu\nu}=K_{,1}\partial_\mu\phi\,\partial_\nu\phi+(K-V)g_{\mu\nu}$ and $\pi$ for the power law~\eqref{eq:powerlaw}, we find
\begin{equation}
 \begin{aligned}
 \Delta_\rho &\equiv \frac{\delta_\nabla\rho_\phi}{\rhok}
   =\frac{\alpha(3-2\alpha)}{2\alpha-1}\,r_\nabla,\\
 \Delta_{\rho+p} &\equiv \frac{\delta_\nabla(\rho_\phi+p_\phi)}{(\rho_\phi+p_\phi)_0}
   =\left(\frac43-\alpha\right)r_\nabla,\\
 \Delta_\pi &\equiv \frac{\delta_\nabla\pi}{\pi_0}
   =-(\alpha-1)\,r_\nabla .
 \end{aligned}
 \label{eq:background-gradient-terms}
\end{equation}
Here $(\rho_\phi+p_\phi)_0=2X_0K_{,1}$ and $\pi_0=K_{,1}\dot\varphi$ are evaluated on the homogeneous background.
At fixed $H$, $\Delta_\pi$ is also the relative correction to the friction term $3H\pi$, not to the full momentum equation.
For $\alpha=2$, the two stress-tensor corrections have magnitude $\mathcal R_H$, but the momentum correction has magnitude $r_\nabla>\mathcal R_H$.
For $\alpha=3$, all three magnitudes exceed $\mathcal R_H$: they are $9r_\nabla/5$, $5r_\nabla/3$, and $2r_\nabla$, respectively.
Thus a cut on the energy carried by the fluctuations need not impose the same cut on the scalar terms retained in the background equations.

For a diagnostic that also bounds these corrections, we consider the kinetic density measured in the scalar rest frame~\cite{Appignani:2009sx}.
For a timelike field gradient this density is $\rho_{\rm rest,kin}=2XK_{,1}-K$, which reduces to $\rhok$ on the homogeneous background.
Since $\dd\rho_{\rm rest,kin}/\dd X=D$, its gradient-induced change at fixed $\dot\phi$ and the diagnostic of Eq.~\eqref{eq:gradient} are
\begin{equation}
 \delta_\nabla\rho_{\rm rest,kin}=-\frac{D}{2}G,\qquad
 \Rgrad=\frac{|\delta_\nabla\rho_{\rm rest,kin}|}{\rhok}
       =\alpha\,r_\nabla .
 \label{eq:rest-gradient}
\end{equation}
Thus $\rhog$ is the magnitude of the decrease in the rest-frame kinetic density.
We note that in the canonical limit $\alpha=1$, both $\mathcal R_H$ and $\Rgrad$ reduce to $r_\nabla$.

At fixed $\alpha$ these ratios are proportional to $r_\nabla$: their magnitudes peak at the same time along a given trajectory, but the same numerical threshold gives different cuts.
For the benchmarks considered here,
\begin{equation}
 \max\!\left\{r_\nabla,\mathcal R_H,
       |\Delta_\rho|,|\Delta_{\rho+p}|,|\Delta_\pi|\right\}
 \leq \Rgrad .
\end{equation}
At every scan point with $\Rmax\leq r$, each of the gradient measures on the left-hand side is therefore at most $r$ at every sampled time.
This is the sense in which our cut is conservative: it bounds the explicit spatial-gradient corrections above.

\section{Numerical treatment of homogeneous backreaction}\label{app:numerics}

We follow the mode-by-mode implementation of homogeneous backreaction in Refs.~\cite{Garcia-Bellido:2023ser,Barbon:2025wjl}.
An alternative is to evolve a hierarchy of gauge-field correlators rather than individual modes~\cite{Gorbar:2021rlt}; this approach has also been used to compute GW spectra in canonical axion inflation~\cite{vonEckardstein:2025oic}.
The extension to a non-canonical kinetic term changes the inflaton and Hubble equations, while the gauge mode equation and the construction of its expectation values are unchanged.
We describe these steps here in the notation of those works.

\subsection{Rescaled evolution equations}

We use $N=\ln a$, with $a(0)=1$, as the time variable and supplement Eq.~\eqref{eq:potential-variables} with
\begin{equation}
 \widetilde H=\frac{\Mpl H}{\sqrt{V_0}},\qquad
 \widetilde k=\frac{\Mpl k}{\sqrt{V_0}},\qquad
 \widetilde V_0=\frac{V_0}{\Mpl^4},\qquad
 \widetilde K=\frac{K}{V_0}.
 \label{eq:numerical-variables}
\end{equation}
Writing $p\equiv\dd\widetilde\varphi/\dd N=2\xi$ for the numerical evolution, we have $\widetilde X\equiv X/V_0=\widetilde f^2\widetilde H^2p^2/2$.
Eliminating $\rho_A$ between Eqs.~\eqref{eq:friedmann} and~\eqref{eq:hdot} gives the system integrated numerically,
\begin{align}
 \frac{\dd\widetilde\varphi}{\dd N}&=p,\nonumber\\
 D\frac{\dd p}{\dd N}
 &=-\left(3K_{,1}+D\frac{\dd\ln\widetilde H}{\dd N}\right)p
 -\frac{\widetilde V_{,\widetilde\varphi}}{\widetilde f^2\widetilde H^2}
 +\frac{\avg{\hat E_i\hat B_i}}{\widetilde f^2 V_0\widetilde H^2},
 \label{eq:numerical-inflaton}\\
 \frac{\dd\widetilde H}{\dd N}
 &=-2\widetilde H
 +\frac{K_{,1}\widetilde f^2\widetilde H p^2}{6}
 +\frac{2(\widetilde V-\widetilde K)}{3\widetilde H}.
 \label{eq:numerical-hubble}
\end{align}
The functions $K_{,1}$ and $D$ are evaluated at the evolving $X$.
The canonical equations are recovered by setting $K_{,1}=D=1$ and $\widetilde K=\widetilde X$.

For the trajectories considered here, $\dot\varphi>0$, and only the amplified positive-helicity gauge modes are retained in the produced-field source.
To remove their rapid vacuum phase, we evolve
\begin{equation}
 \bar A_+(N,\widetilde k)
 =\sqrt{2k}\,e^{ik(\tau-\tau_0)}A_+(\tau,k),
 \qquad \frac{\dd\tau}{\dd N}=\frac1{aH}.
 \label{eq:numerical-gauge-rescaling}
\end{equation}
Equation~\eqref{eq:gauge} then becomes
\begin{equation}
 \frac{\dd^2\bar A_+}{\dd N^2}
 +\left(1+\frac{\dd\ln\widetilde H}{\dd N}
 -\frac{2i\widetilde k}{e^N\widetilde H}\right)
 \frac{\dd\bar A_+}{\dd N}
 -\frac{\widetilde k p}{e^N\widetilde H}\bar A_+=0.
 \label{eq:numerical-gauge}
\end{equation}
Choosing the constant vacuum phase appropriately, the initial conditions are $\bar A_+=1$ and $\dd\bar A_+/\dd N=0$.
For the forward background evolution we set $\widetilde H(0)=1/\sqrt3$ and initialize the inflaton velocity with the slow-roll relation for the chosen kinetic function.
This relation is used only for initialization; the subsequent evolution follows the coupled equations above.

\subsection{Momentum grid and ultraviolet treatment}

We discretize $\ln\widetilde k$ uniformly, with spacing $\Delta\ln\widetilde k$.
In terms of the rescaled gauge modes, the backreaction source is evaluated as
\begin{equation}
 \frac{\avg{\hat E_i\hat B_i}}{V_0}
 \simeq-\frac{\widetilde V_0\widetilde H}{8\pi^2e^{3N}}
 \Delta\ln\widetilde k\sum_j
 R(N,\widetilde k_j)\,\widetilde k_j^3
 \frac{\dd|\bar A_+(N,\widetilde k_j)|^2}{\dd N}.
 \label{eq:numerical-eb}
\end{equation}
Here $R$ excludes unamplified ultraviolet modes from the produced-field expectation value.
Following Ref.~\cite{Garcia-Bellido:2023ser}, we use the smooth window
\begin{equation}
 R(N,\widetilde k)=\frac12\left[
 1+\tanh\left(s\ln\frac{\widetilde k_{\rm reg}(N)}{\widetilde k}\right)
 \right],\qquad s=10^3.
 \label{eq:numerical-window}
\end{equation}
The instantaneous edge of the instability band is $\widetilde k_{\rm thr}=2e^N\widetilde H\xi=e^N\widetilde H p$.
We track its previous maxima and use a smooth maximum of the current threshold and the largest stored value to define $\widetilde k_{\rm reg}$.
Thus modes amplified during an earlier burst remain in the source when the inflaton decelerates and the instantaneous band contracts.

A separate window, obtained from Eq.~\eqref{eq:numerical-window} by replacing $\widetilde k_{\rm reg}$ with $10\widetilde k_{\rm reg}$, controls the activation of gauge modes.
It multiplies the first-order evolution equations for $\bar A_+$ and $\dd\bar A_+/\dd N$, keeping modes far in the ultraviolet at their vacuum initial values and activating them before they enter the instability band.
This avoids resolving rapid oscillations of modes that do not yet contribute to particle production.
The background and the active gauge modes are advanced together with an adaptive Runge--Kutta integrator, updating the source in Eq.~\eqref{eq:numerical-eb} from the mode amplitudes at each step.
The cutoff history is updated at maxima of $\widetilde k_{\rm thr}$ encountered during the evolution.

The stored background and gauge histories are then used to construct the retarded Green functions and source correlators in Sec.~\ref{sec:model}.
The sourced scalar and tensor perturbations are computed on this background, without feeding them back into the homogeneous evolution.
The tensor spectrum is evaluated at $N=60$, while the scalar gradient ratio is followed in time to determine its maximum, including the relaxation after the main production stage.

\section{Additional scan maps and sampled maxima}\label{app:scan-maps}

\begin{figure}[!tbp]
 \centering
 \includegraphics[width=0.76\linewidth]{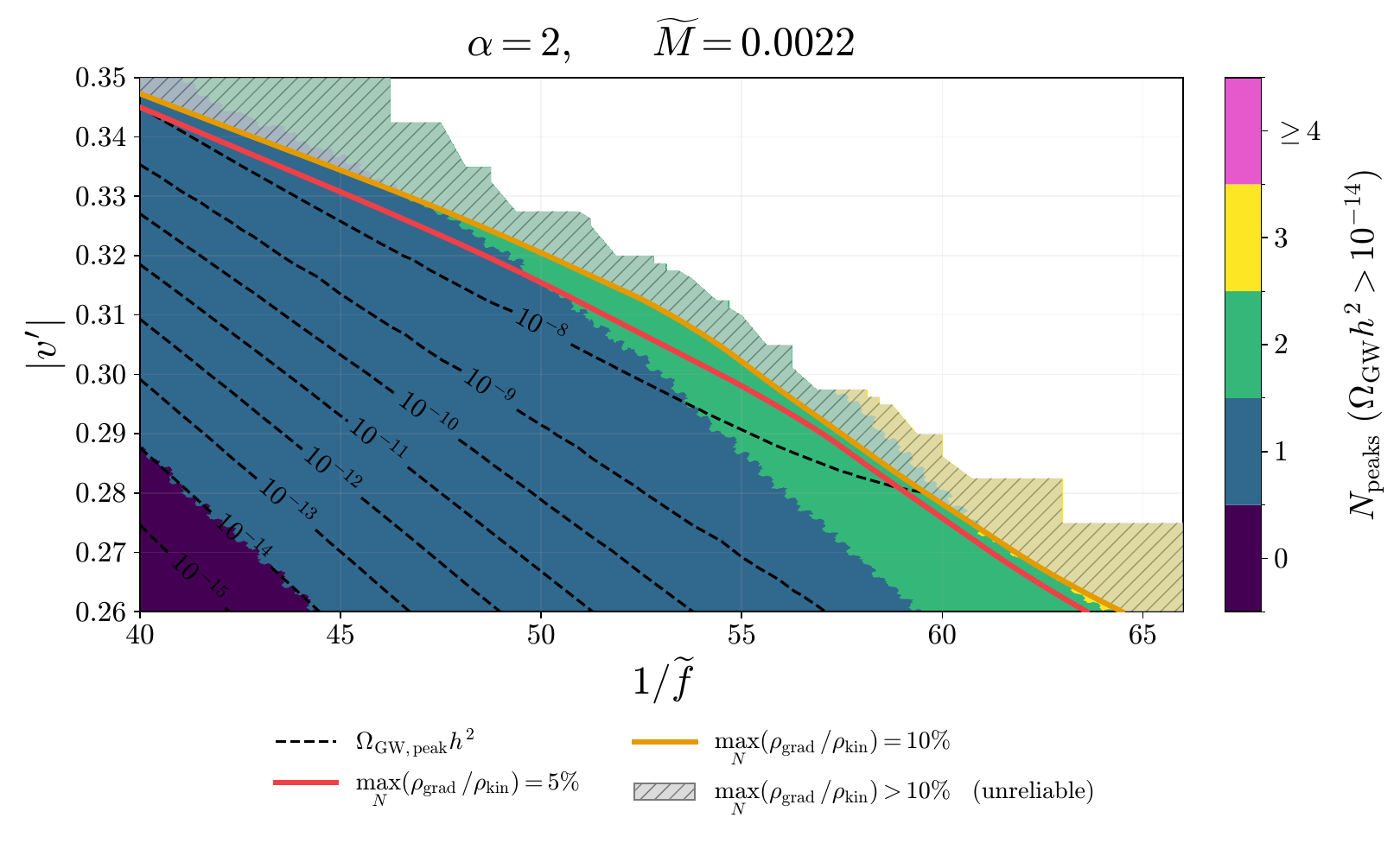}\\[3mm]
 \includegraphics[width=0.76\linewidth]{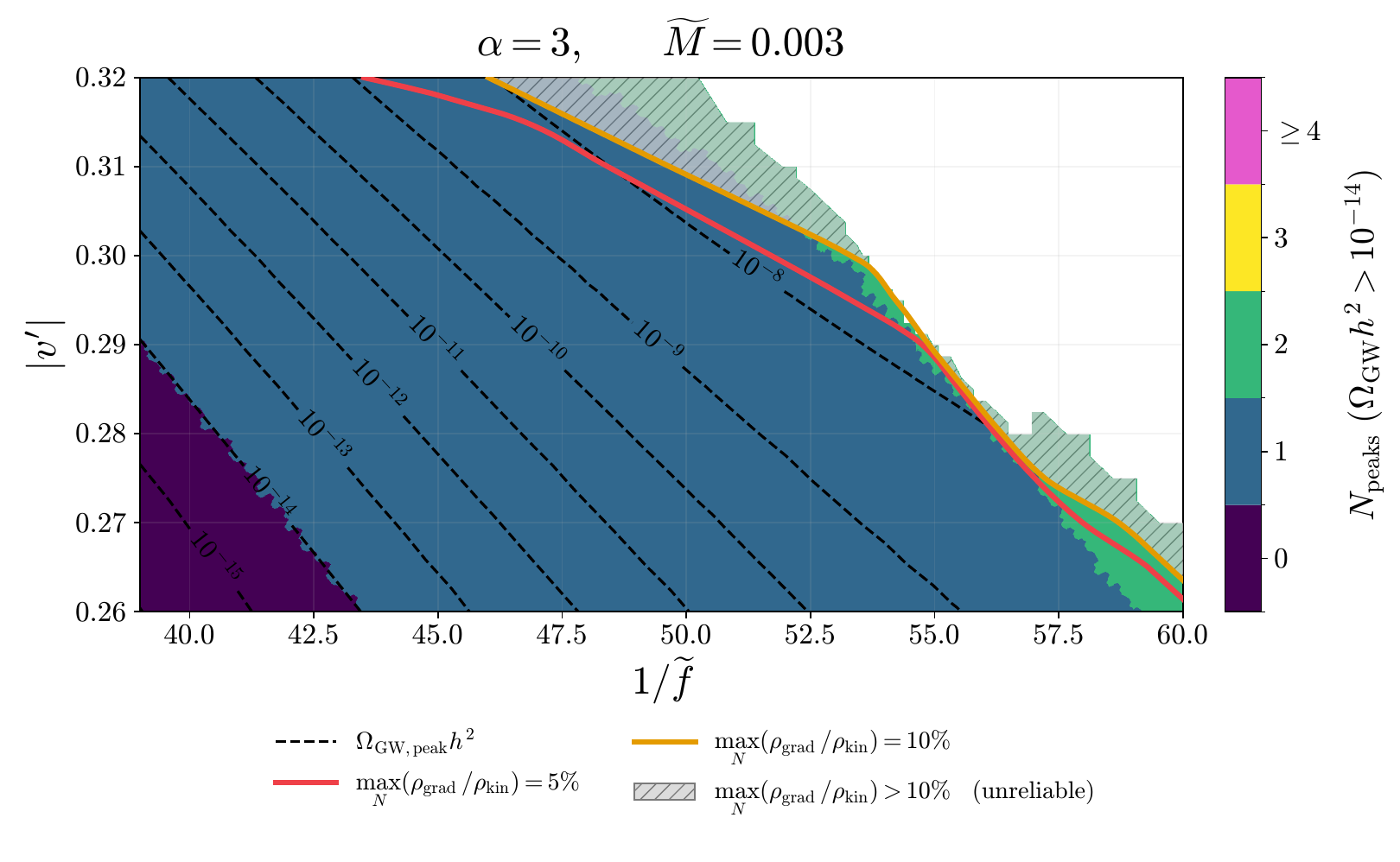}
 \caption{Additional power-law benchmarks: $\alpha=2$, $\widetilde M=0.0022$ (top) and $\alpha=3$, $\widetilde M=0.003$ (bottom).
 Colors, GW-amplitude contours and gradient boundaries are as in Fig.~\ref{fig:scans}.}
 \label{fig:additional-scans}
\end{figure}

Figure~\ref{fig:additional-scans} completes the reference map in Fig.~\ref{fig:scans} by varying one kinetic parameter at a time.
The upper panel changes $\widetilde M$ at fixed $\alpha=2$; the lower panel changes $\alpha$ at fixed $\widetilde M=0.003$.
Together they show how taking the maximum over the central slope in Sec.~\ref{sec:gw-envelope} selects different regions of the parameter plane.

For example, at $1/\widetilde f=45$ and $|v'|=0.305$, lowering $\widetilde M$ from $0.003$ to $0.0022$ at $\alpha=2$ reduces the peak GW amplitude from $8.7\times10^{-9}$ to $1.5\times10^{-10}$.
Yet at the same coupling both models reach about $1.9\times10^{-8}$ under the $5\%$ cut when $|v'|$ is varied: the smaller $\widetilde M$ requires a steeper central slope.

The lower panel illustrates why the gradient contours can lie close together even when the GW amplitude varies little.
At fixed $|v'|=0.29$, a second GW peak is already present before the gradient ratio reaches $5\%$.
As $1/\widetilde f$ increases from $54.73$ to $54.90$, $\Rmax$ rises from $4.8\%$ to $11.3\%$, while the height of the dominant GW peak increases by only about $4\%$.
At both couplings, the gauge-field energy density peaks about five e-folds before the inflaton reaches the shallow final branch.
What changes is the time at which the gradient ratio is largest: at the weaker of the two couplings it peaks during the main production episode, whereas at the stronger coupling it peaks just after entry into the final branch.
There the gauge force is still comparable to the much smaller potential slope, and the resulting deceleration increases the gradient ratio without a comparable increase in the dominant GW peak.
The $5\%$ and $10\%$ gradient contours are therefore close together in this region even though the GW amplitude varies only modestly between them.

For comparison with the interpolated envelope, we also report the largest amplitudes measured directly in the higher-resolution subset $\mathcal S_{\rm fine}$ of the three original maps:
\begin{equation}
 \Omega_{\rm GW,samp}(r)h^2\equiv
 \max_{\substack{(\widetilde f,|v'|)\in\mathcal S_{\rm fine}\\
                         \Rmax(\widetilde f,|v'|)\leq r}}
 \left[\Omega_{\rm GW,peak}(\widetilde f,|v'|)h^2\right],\qquad r=0.05,\ 0.10 .
 \label{eq:envelope}
\end{equation}
Table~\ref{tab:amplitudes} gives this maximum over both scan coordinates for each benchmark; it is taken over individual calculated spectra, not over the interpolated envelope of Eq.~\eqref{eq:fixed-coupling-envelope}.
These spectra provide individual examples with GW peaks above $10^{-8}$ at the $5\%$ gradient level in all three non-canonical models.

\begin{table}[htbp]
 \centering
 \begin{tabular}{cccc}
 \toprule
 $\alpha$ & $\widetilde M$ & $\Omega_{\rm GW,samp}(0.05)h^2$
 & $\Omega_{\rm GW,samp}(0.10)h^2$\\
 \midrule
 $2$ & $0.0022$ & $2.02\times10^{-8}$ & $2.98\times10^{-8}$\\
 $2$ & $0.0030$ & $1.79\times10^{-8}$ & $2.71\times10^{-8}$\\
 $3$ & $0.0030$ & $1.38\times10^{-8}$ & $1.96\times10^{-8}$\\
 \bottomrule
 \end{tabular}
\caption{Largest directly sampled GW peaks in the higher-resolution subset of the two-dimensional maps.
No interpolation in coupling or slope is used here, unlike in Fig.~\ref{fig:envelope-grad5}.}
 \label{tab:amplitudes}
\end{table}

\bibliographystyle{JHEP}
\bibliography{references}
\end{document}